\documentclass[11pt]{article}
\usepackage[letterpaper,margin=1in]{geometry}
\usepackage[T1]{fontenc}
\usepackage{lmodern}
\usepackage{microtype}
\usepackage{amsmath,amssymb,amsthm,mathtools}
\usepackage{enumitem,booktabs,tabularx,array}
\usepackage{xcolor,tikz}
\usepackage{color-edits}
\addauthor{bl}{blue}
\usetikzlibrary{arrows.meta,positioning}
\usepackage{float,placeins,needspace}
\usepackage[numbers,sort&compress]{natbib}
\usepackage{caption}
\usepackage[hidelinks]{hyperref}
\newcommand{\papertitle}{Query Lower Bounds for Black-Box\texorpdfstring{\\}{ }Dominant-Strategy Truthful Reductions}
\hypersetup{pdftitle={\papertitle},
 pdfauthor={Kiarash Banihashem, MohammadTaghi Hajiaghayi, Brendan Lucier}}
\usepackage[nameinlink,noabbrev]{cleveref}

\newtheorem{theorem}{Theorem}
\newtheorem{lemma}{Lemma}
\newtheorem{corollary}{Corollary}
\newtheorem{claim}{Claim}

\theoremstyle{definition}
\newtheorem{definition}{Definition}
\theoremstyle{remark}

\renewenvironment{abstract}
  {\begin{center}\begin{minipage}{0.90\textwidth}
   \begin{center}\bfseries Abstract\end{center}\normalsize}
  {\end{minipage}\end{center}\vspace{0.6em}}

\title{\papertitle}
\author{\begin{tabular}{ccc}
 Kiarash Banihashem & MohammadTaghi Hajiaghayi & Brendan Lucier\\
 \small University of Maryland & \small University of Maryland & \small Microsoft Research
\end{tabular}}
\date{}
\begin{document}
\maketitle
\vspace{-1.2\baselineskip}

\begin{abstract}
For independent single-parameter values in $[0,1]$, black-box reductions can achieve Bayesian incentive compatibility with additive expected welfare loss at most $\varepsilon$ using polynomially many queries in $n$ and $1/\varepsilon$. Can the same guarantee hold under dominant-strategy incentive compatibility? We prove a stretched-exponential query lower bound even when each of the $n$ agents independently has value $1/2$ or $1$ with equal probability. For some absolute $\beta>0$ and all sufficiently large $n$, every reduction that is dominant-strategy truthful in expectation and uses at most $\exp(\beta n^{1/100})$ expected queries on every deterministic binary allocation oracle loses $\Omega(n^{9/50})$ in expected welfare on some oracle. Our lower bound holds even under downward-closed feasibility constraints, where the simulator may discard arbitrary fractions of any observed allocation. The expected query complexity is measured over both the truthful valuation profile and the simulator's internal randomness.
\end{abstract}

\section{Introduction}\label{sec:introduction}

A black-box reduction in algorithmic mechanism design takes an allocation algorithm as an oracle, queries it on selected profiles of reported values, and uses the answers to implement a truthful mechanism, aiming to preserve welfare (the total value of allocated service). The reduction does not inspect the algorithm's internal implementation or redesign it for the particular feasibility constraint. The attraction is modularity: advances in allocation algorithms could be converted into advances in truthful mechanisms. The central question is how much welfare must be lost, or how many oracle queries must be made, to obtain this incentive guarantee. Here we consider single-parameter agents, each of whom has one private value per unit of service, and compare the mechanism's expected welfare with the oracle's expected welfare under a known prior on values.

The answer depends on what truthfulness requires. Under Bayesian incentive compatibility (BIC), an agent evaluates a possible misreport by averaging over the other agents' independently drawn values, assuming that they report truthfully, as well as over the mechanism's randomness. Dominant-strategy incentive compatibility (DSIC) requires truthful reporting to be optimal for every fixed profile of the other agents' reports; in our randomized setting, utility is still averaged over the mechanism's randomness. Thus DSIC does not rely on averaging away unfavorable configurations of other reports. For independent single-parameter values in $[0,1]$, Hartline and Lucier~\cite{HL10} show that a black-box reduction can achieve BIC with additive expected welfare loss at most $\varepsilon$ using $\operatorname{poly}(n,1/\varepsilon)$ queries. This makes arbitrarily small additive loss accessible with polynomially many queries for each fixed accuracy. Can the same expected-welfare guarantee be obtained under DSIC?

Chawla, Immorlica, and Lucier~\cite{CIL12} show that black-box reductions to truthfulness can incur a polynomial loss in the worst-case approximation ratio. A profile witnessing this loss may have negligible probability under the prior. Consequently, a worst-case loss alone need not imply a significant loss in expected welfare: the mechanism might perform poorly only on inputs that almost never occur. The prior-expected benchmark asks whether truthfulness forces a loss that remains visible after averaging over the agents' values. Chawla, Immorlica, and Lucier~\cite{CIL12} explicitly leave truthful-in-expectation reductions for prior-expected welfare open. Gergatsouli, Lucier, and Tzamos~\cite{GLT19} obtain expected-welfare impossibilities for single-parameter maximal-in-distributional-range (MIDR) transformations and for a single multidimensional buyer, while leaving general single-parameter DSIC transformations open. MIDR requires maximizing expected reported welfare over a fixed family of allocation distributions, an additional structure that general DSIC mechanisms need not have. We ask: can a general DSIC reduction preserve expected welfare up to a small additive loss with polynomially many queries?

\paragraph{Our contributions.}

We prove that even an additive loss of $1/2$ requires $\exp(\Omega(n^{1/100}))$ expected queries on some deterministic binary allocation oracle. Each agent independently has value $1/2$ or $1$ with equal probability, and the reduction may discard arbitrary fractions of the service in any one observed allocation. The bound holds even when the reduction can spend many queries on rare reports, since we average over the truthful profile and the reduction's randomness. Thus, for this prior, the same additive welfare guarantee that admits a polynomial-query BIC reduction requires stretched-exponentially many queries under DSIC. The oracle is an arbitrary function, with no efficient or succinct implementation assumed; the reduction learns feasibility only through observed answers and the promise of downward closure.

Downward closure allows service to be withheld without violating feasibility: any allocation dominated coordinatewise by a feasible allocation is also feasible. The reduction is therefore not required to return an oracle answer unchanged; it may reduce the service to any subset of agents, including by fractional amounts, within one observed answer. Our lower bound shows that this freedom is insufficient to preserve welfare nearly losslessly. Moreover, the bound is on information acquired through queries, not on computation between them, and it cannot be avoided simply by concentrating expensive searches on rare truthful profiles.

\paragraph{Our techniques.}

We construct an oracle with many hidden groups, each having a distinguished subset that controls its eligibility. A group can retain a score advantage as the number of high reports in that subset crosses the eligibility threshold, but finding it above the threshold requires many queries. Averaging DSIC constraints across nearby report layers shows that avoiding this discovery requires costly withholding of low-type service; a separate argument bounds welfare gains that could compensate for the loss.

The incentive constraint underlying the argument is local: with all other reports fixed, increasing an agent's reported value cannot decrease its expected service in a DSIC mechanism. The oracle's eligibility rule creates conflicts with this requirement across neighboring profiles. A reduction may try to resolve a conflict by withholding service at the lower report, or by finding another observed allocation that provides service at the higher report. Our construction makes suitable alternatives difficult to discover and limits the substitute service supplied by other groups. Summing the local constraints over many agents and nearby layers of profiles turns these conflicts into a prior-expected welfare loss, even when the reduction may discard service. This replaces the global welfare comparisons available in an MIDR argument with constraints that apply to general single-parameter DSIC.

\paragraph{Discussion: Additive versus Multiplicative Approximation.}
Our lower bound separation concerns additive loss in expected welfare, rather than constant-factor approximation. Indeed, for the prior used in our construction there is a one-query DSIC reduction that simply ignores the submitted reports, draws an independent prior profile $Y$, returns $A(Y)$, and charges zero. Its expected welfare is $\frac34\mathbb{E}\|A(Y)\|_1\geq\frac34 W(A)$, where $W(A)$ denotes the oracle's prior-expected welfare.

Our result therefore leaves open whether a general single-parameter DSIC black-box reduction can preserve a constant fraction of prior-expected welfare with polynomially many queries for arbitrary independent priors, the question posed by Gergatsouli, Lucier, and Tzamos~\cite{GLT19}. The simple constant-factor mechanism above uses the particular bounded ratio between the two values in our prior; it does not provide a uniform constant-factor guarantee for arbitrary priors. Resolving that broader question would distinguish whether the cost of dominant-strategy truthfulness is confined to near-lossless preservation or can also preclude coarse welfare approximation.

\section{Model and main result}\label{sec:model}

\subsection{Reports, allocations, and oracle access}

Let $n$ be the number of agents and write $[n]=\{1,\ldots,n\}$. Each agent has a value in $\{1/2,1\}$ for one unit of service and submits a report in the same set indicating its value. We identify a report profile with the set $v\subseteq[n]$ of agents reporting $1$. Write $u(v)$ for the vector of reported values, with
\[
 u_r(v)=\frac{1+\mathbf 1_{\{r\in v\}}}{2}\qquad(r\in[n]),
\]
where $\mathbf 1_E$ denotes the indicator of $E$.

Under the known prior, agents' values are independent and each value occurs with probability $1/2$. The truthful profile $V$ is therefore uniform over the subsets of $[n]$.

An \emph{allocation oracle} is a deterministic map $A:2^{[n]}\to\{0,1\}^n$. Given a report $v$ and query access to $A$, a \emph{simulator} $M$ chooses an allocation and payments. Its goal is to implement a DSIC mechanism while preserving the oracle's expected welfare. For each $n$, the same simulator must work for every oracle. It may use private randomness, unrestricted computation, and adaptive queries at any profiles. Its only information about $A$ comes from the answers to those queries.

The simulator knows that the feasible set is downward closed and that every oracle answer is feasible. It has no other access to the feasibility constraint. Downward closure means that if $y$ is feasible and $0\le x\le y$ coordinatewise, then $x$ is feasible. In particular, the smallest downward-closed family containing the range of $A$ is
\[
 \mathcal F_A=\bigcup_{y\subseteq[n]}\{x\in[0,1]^n:x\le A(y)\}.
\]
All vector inequalities are coordinatewise.

Let $X^A(v)$ denote the simulator's realized allocation. The simulator may always return zero. For each nonzero output, some answer $P$ observed in that execution must satisfy
\begin{equation}\label{eq:domination}
 0\le X^A(v)\le P.
\end{equation}
The simulator may randomize over answers and discard any fraction of each coordinate of the chosen answer.

\paragraph{Why one observed answer suffices to characterize feasibility.}
Downward closure guarantees feasibility under~\eqref{eq:domination}. Conversely, suppose a simulator violates this requirement with positive probability on some oracle and report. There are only countably many finite transcripts of queries and answers, so the violation occurs with positive probability on one fixed transcript. Define $A'$ to agree with $A$ on the queried profiles and return zero elsewhere. With the same random coins, every execution producing this transcript on $A$ follows the same queries and returns the same output on $A'$. Yet every nonzero vector in $\mathcal F_{A'}$ is dominated by an answer on that transcript. The simulator would therefore be infeasible with positive probability on the valid instance $(A',\mathcal F_{A'})$. Thus a simulator guaranteeing feasibility on every instance must satisfy~\eqref{eq:domination} almost surely whenever its output is nonzero.

\subsection{Incentives and expected query complexity}

An agent of value $\theta$ receiving service $x$ and paying $\pi$ has utility $\theta x-\pi$. Expected payments are finite, and we impose no individual-rationality or budget constraints. A mechanism is \emph{dominant-strategy incentive compatible in expectation} (DSIC) if, for every agent and every fixed profile of the other agents' reports, truthful reporting maximizes expected utility over the simulator's internal randomness $\omega$. By the single-parameter characterization~\cite{Myerson81,AT01,BKS15}, DSIC implies monotonicity of expected service. For every $i\in[n]$ and $v\subseteq[n]\setminus\{i\}$,
\begin{equation}\label{eq:monotonicity}
 \mathbb E_\omega[X_i^A(v\cup\{i\})]\ge \mathbb E_\omega[X_i^A(v)].
\end{equation}

Let $N^A(v,\omega)$ count all queries in one execution, including preprocessing and payment computation. Preprocessing is charged in full to that execution. Define total expected welfare and expected query cost by
\begin{align*}
 W(A)&=\mathbb E_V[u(V)\cdot A(V)],\\
 W(M^A)&=\mathbb E_{V,\omega}[u(V)\cdot X^A(V)],\\
 q_M(A)&=\mathbb E_{V,\omega}[N^A(V,\omega)].
\end{align*}

\subsection{The lower bound}

Define the even integer $h$ and the expected query cap $Q$ by
\begin{equation}\label{eq:main-parameters}
h=2\left\lfloor\frac{n^{1/50}}{2}\right\rfloor,
\qquad Q=\exp(\sqrt h).
\end{equation}
\begin{theorem}\label{thm:main}
There exist absolute constants $c>0$ and $n_0\in\mathbb N$ such that the following holds for every $n\ge n_0$. Suppose a simulator $M$ is DSIC for every deterministic binary allocation oracle and satisfies
\[
 q_M(A)\le Q\qquad\text{for every such oracle }A.
\]
Then there exists a deterministic binary allocation oracle $A$ for which
\begin{equation}\label{eq:main-loss}
 W(A)-W(M^A)\ge c n^{9/50}.
\end{equation}
\end{theorem}

Taking the target additive loss to be $1/2$ gives the following query lower bound.

\begin{corollary}\label{cor:additive}
For every sufficiently large $n$, suppose a simulator $M$ is DSIC for every deterministic binary allocation oracle and guarantees
\[
 W(M^A)\ge W(A)-\tfrac12\qquad\text{for every such oracle }A.
\]
Then some deterministic binary allocation oracle $A$ satisfies
\[
 q_M(A)\ge\exp\!\left(\Omega(n^{1/100})\right).
\]
\end{corollary}
\begin{proof}
For sufficiently large $n$, $cn^{9/50}>1/2$. Theorem~\ref{thm:main} therefore implies $q_M(A)>Q$ for some $A$. By~\eqref{eq:main-parameters}, $\sqrt h\sim n^{1/100}$.
\end{proof}

\section{Related work}\label{sec:related}

\paragraph{Single-parameter incentives and payment computation.}
Nisan and Ronen~\cite{NR01} introduced the algorithmic mechanism-design framework. In single-parameter settings, Myerson~\cite{Myerson81} and Archer and Tardos~\cite{AT01} characterize the allocation rules implementable with truthful payments by monotonicity. Given a monotone allocation rule, Babaioff, Kleinberg, and Slivkins~\cite{BKS15} give a randomized payment transformation that calls the rule once and retains its outcome with high probability. Our lower bound concerns the preceding task of obtaining a monotone allocation rule with high expected welfare from queries to an arbitrary algorithm.

\paragraph{Bayesian black-box reductions.}
Bayesian incentive compatibility, abbreviated BIC, averages an agent's incentive constraint over the other agents' values as well as the mechanism's randomness. Hartline and Lucier~\cite{HL10} show that, in single-parameter settings, a black-box transformation can achieve BIC while preserving expected welfare up to an arbitrarily small additive error, with polynomial dependence on the inverse error parameter. They also obtain a multiplicative expected-welfare guarantee; in general its running time depends on inverse expected welfare, while for downward-closed feasibility they give an approximation-preserving reduction with polynomial dependence on the number of agents and inverse accuracy, and logarithmic dependence on the inverse of the largest agent's expected value. Their general construction requires the ability to draw conditional samples from the prior. For our explicitly known two-point prior, these conditional samples can be generated directly. Also, as in our model, their construction uses oracle-observed allocations without a separate feasibility oracle. Hartline, Kleinberg, and Malekian~\cite{HKM15} extend the reduction framework through matching-based constructions for richer type spaces. Bei and Huang~\cite{BH11} independently develop reductions through fractional assignments, obtaining approximate BIC and small welfare loss in their black-box implementation. Dughmi, Hartline, Kleinberg, and Niazadeh~\cite{DHKN21} use Bernoulli-factory techniques to obtain exact BIC for multidimensional and continuous types. These positive results explain why the incentive quantifier matters: our theorem retains the prior-expected welfare benchmark but requires truthfulness for every fixed profile of the other reports.

\paragraph{Repairing Bayesian incentives and optimizing revenue.}
Black-box reductions also connect Bayesian revenue optimization to algorithmic optimization. Cai, Daskalakis, and Weinberg~\cite{CDW26} develop a general framework based on perturbed optimization problems. A related line of work starts from an approximately BIC mechanism and repairs its incentive constraints. Cai, Oikonomou, Velegkas, and Zhao~\cite{COVZ21} obtain exact BIC with small revenue loss for downward-closed outcome spaces using samples from the type distributions and queries to the input mechanism. Their complexity is polynomial in the individual type-space sizes, under bounded valuations and individual rationality. Conitzer, Feng, Parkes, and Sodomka~\cite{CFPS22} preserve welfare while repairing approximate Bayesian incentives, assuming access to interim allocation and payment quantities. Interim quantities average over the other agents' types; obtaining them exactly supplies information beyond individual allocation-oracle replies.

Maheshwari, Weinberg, and Xue~\cite{MWX26} obtain polynomial sample complexity for exact BIC with small revenue loss when additive bidders have independent bounded item values. Their transformation starts from an approximately BIC, individually rational mechanism with bounded input payments. Their stated polynomial resource guarantee concerns samples from the value distributions, rather than the allocation-oracle query budget studied here. These developments make the access model and the incentive quantifier consequential even within Bayesian reductions. They do not give the dominant-strategy transformation considered in our theorem.

\paragraph{Positive reductions with additional optimization structure.}
Dominant-strategy reductions are possible when the underlying algorithmic information is stronger than arbitrary allocation-oracle access. Lavi and Swamy~\cite{LS11} use linear programming and an approximation algorithm whose guarantee is measured against the fractional optimum to construct randomized truthful mechanisms with the corresponding approximation guarantee for suitable packing problems. Dughmi and Roughgarden~\cite{DR14} convert fully polynomial-time approximation schemes for binary packing problems of polynomial dimension into truthful-in-expectation schemes. A fully polynomial-time approximation scheme has running time polynomial in both the input length and the inverse accuracy parameter. Such a scheme gives a family of arbitrarily accurate optimization procedures, not merely a single allocation rule of unspecified quality. Neither result supplies the transformation ruled out here, since our oracle comes with no relaxation, integrality-gap guarantee, or approximation scheme.

Positive results also depend on the structure of the value domain. For downward-closed environments with two positive values, Suksompong~\cite{Suk19} gives a polynomial-time monotone transformation that preserves expected welfare under the uniform prior when the ratio of the high to the low value exceeds twice the number of agents. Our lower bound instead fixes that ratio at two, so it does not contradict this positive result. Suksompong also shows that returning the oracle's allocation at the all-low profile preserves the low-to-high value ratio times the oracle's worst-case approximation guarantee. For a constant value ratio this is a constant-factor approximation-preserving reduction, but it need not preserve a constant fraction of the oracle's welfare at every profile or nearly preserve its prior-expected welfare.

\paragraph{Worst-case impossibility results.}
Chawla, Immorlica, and Lucier~\cite{CIL12} show that a general black-box transformation truthful in expectation can lose a polynomial factor in the worst-case approximation ratio. Their transformation learns feasible allocations through oracle answers. For downward-closed environments, Suksompong~\cite{Suk19} proves that, when two positive values have constant ratio, no polynomial-time monotone transformation preserves a constant fraction of the oracle's welfare at every input, even with randomization and polynomially many feasibility-membership queries. This pointwise welfare requirement differs from preserving the worst-case approximation ratio, for which the positive result above applies. Pass and Seth~\cite{PS14} strengthen the computational impossibility framework by giving the transformation access to a description of feasibility, assuming the existence of one-way functions. That result concerns polynomial computation under richer access. Our theorem is an unconditional query lower bound with unrestricted computation between queries and the explicit observed-answer feasibility rule.

\paragraph{Lower bounds with priors.}
A mechanism is \emph{maximal in distributional range}, abbreviated MIDR, if it maximizes expected reported welfare over a fixed family of allocation distributions~\cite{DD09}. Gergatsouli, Lucier, and Tzamos~\cite{GLT19} prove polynomial-factor losses in prior-expected welfare for single-parameter MIDR transformations and for DSIC transformations with one multidimensional additive buyer, even for downward-closed feasibility. Their single-parameter lower bound concerns a multiplicative welfare approximation guarantee under MIDR, whereas ours concerns an additive welfare guarantee under general single-parameter DSIC.

The main information-theoretic obstruction that we use in our proof is related to a hidden-set construction of Gergatsouli, Lucier, and Tzamos~\cite{GLT19}. Their MIDR argument compares welfare across different profiles, whereas general single-parameter DSIC constrains only an agent's own expected service as its own report changes. Our proof sums these local constraints over distinguished agents and nearby report layers, using small group overlaps to bound substitute service and accounting for the welfare cost of downward disposal.

\paragraph{Black-box restoration of monotonicity.}
Gergatsouli, Lucier, and Tzamos~\cite{GLT20Mon} also study correction of a scalar function to make it monotone in all coordinates while retaining its expected value under a product distribution. They prove an exponential dependence on dimension. Their feasibility condition bounds the corrected scalar value by oracle values at coordinatewise smaller inputs. Our output is a service vector, and each incentive constraint concerns only an agent's own coordinate when its own report changes. Thus that scalar correction lower bound does not imply the DSIC lower bound here. The adjacent-layer argument below establishes the particular vector inequalities needed for truthfulness.

\section{Proof overview}\label{sec:techniques}

\subsection{The construction and the central challenge}

Recall that each agent independently has value $1/2$ or $1$ with equal probability. We sample $G$ groups $S_1,\ldots,S_G$ independently, each a uniform set of $m$ agents. Within each group $S_i$ we choose a uniform distinguished subset $K_i$ of size $k$. The simulator sees neither the list of groups nor their distinguished subsets. Once the list is fixed, the oracle is deterministic.

At report $v$, the score $s_i(v)=|S_i\cap v|$ counts the high reports in $S_i$. Serving the entire group yields welfare $(m+s_i(v))/2$. The oracle selects a highest-scoring eligible group. Eligibility requires
\[
 s_i(v)\ge b\qquad\text{and}\qquad t_i(v):=|K_i\cap v|\le t_0=k/2.
\]
The oracle returns zero if no group qualifies or if the report is unbalanced, meaning that the total number of high reports is too far from $n/2$.

Suppose one group leads every competitor by a wide margin and exactly half of its distinguished members report high. When one more of them reports high, the group's score increases, yet the oracle stops selecting it. DSIC requires that the agent's expected service cannot decrease. How can the simulator continue to serve this agent?

The simulator starts a fresh execution at each report. It could try to find the group by querying other profiles. Alternatively, it could anticipate the problem by withholding service from low-reporting members before they raise their reports. The first option requires finding a hidden group. The second costs welfare because even a low-reporting agent values service at $1/2$.

To track this cost, call the first observed answer that dominates the simulator's output its \emph{parent} (see~\eqref{eq:domination}). Take the parent to be zero for a zero output. We evaluate the parent at the original report $v$, even if the simulator obtained it at another profile. A shortfall relative to $A(v)$ counts toward the deficit $D$, and a gain counts toward the improvement $U$. We always add the welfare discarded from the parent to $D$. Thus
\[
 \text{oracle welfare}-\text{simulator welfare}=D-U.
\]

The key scale is $g=\sqrt{k}$, the typical fluctuation in the distinguished-subset count. We choose $m=\Theta(n^{2/5})$ and $k=\Theta(n^{9/25})$, so $g=\Theta(n^{9/50})$. Step 1 finds a group whose lead persists as the count crosses the threshold. Step 2 shows why the simulator struggles to find that group and why gains elsewhere are small. Step 3 uses DSIC to show that the resulting deficit outweighs those gains.

\subsection{Step 1. A score advantage persists across the eligibility threshold}

Let $a$ be a reference score near the typical maximum, with the eligibility minimum $b$ slightly below it. With constant probability over the random list and truthful profile $v$, one group $S_i$ satisfies
\[
 a+3g\le s_i(v)\le a+4g,\qquad
 s_j(v)<a-2\ell\ \ (j\ne i),\qquad
 |t_i(v)-t_0|\le g/2.
\]
Here $\ell=o(g)$ bounds how many members of $K_i$ any competing group contains. The groups are sparse enough that this overlap bound holds simultaneously for all pairs with high probability. Also, the total number of high reports concentrates near $n/2$, leaving room to change every report in $K_i$ while preserving balance (see Corollary~\ref{cor:intersections} for the overlap bound).

Fix the reports outside $K_i$. Call the profiles with exactly $t$ high reports in $K_i$ \emph{layer} $t$. We can change which members report high arbitrarily, provided $t$ stays in the central interval $[t_0-g,t_0+g]$. The leader's score can fall by at most $(t_0+g/2)-(t_0-g)=3g/2$, since it depends only on the count. Each competitor can gain at most $\ell$ by the overlap bound. The leader therefore keeps a score advantage of at least $g$, and hence a welfare advantage of at least $g/2$ (see Claim~\ref{cl:separation}).

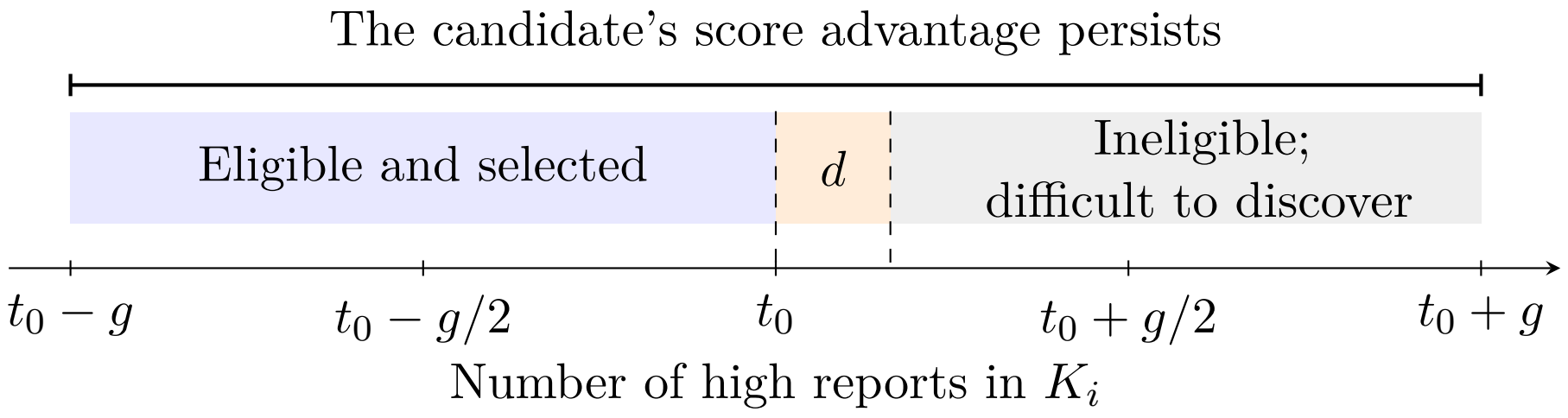
\begin{figure}[H]
\centering
\begin{tikzpicture}[x=1.35cm,y=0.85cm,>=stealth]
  \fill[blue!9] (-4,0.4) rectangle (0,1.4);
  \fill[orange!15] (0,0.4) rectangle (0.65,1.4);
  \fill[gray!13] (0.65,0.4) rectangle (4,1.4);
  \draw[thick] (-4,1.65)--(4,1.65);
  \draw[thick] (-4,1.55)--(-4,1.75);
  \draw[thick] (4,1.55)--(4,1.75);
  \node[align=center] at (0,2.12) {The candidate's score advantage persists};
  \node[align=center] at (-2,0.9) {Eligible and selected};
  \node[align=center,text width=4cm] at (2.4,0.9) {Ineligible;\\difficult to discover};
  \node at (0.325,0.9) {$d$};
  \draw[dashed] (0,0.05)--(0,1.5);
  \draw[dashed] (0.65,0.05)--(0.65,1.5);
  \draw[->] (-4.35,0)--(4.45,0);
  \foreach \x in {-4,-2,0,2,4} {\draw (\x,0.07)--(\x,-0.07);}
  \node[below] at (-4,-0.08) {$t_0-g$};
  \node[below] at (-2,-0.08) {$t_0-g/2$};
  \node[below] at (0,-0.08) {$t_0$};
  \node[below] at (2,-0.08) {$t_0+g/2$};
  \node[below] at (4,-0.08) {$t_0+g$};
  \node[below] at (0,-0.7) {Number of high reports in $K_i$};
\end{tikzpicture}
\caption{The leader's score advantage persists across the central layers. The interval $(t_0,t_0+d]$ is enlarged for visibility.}\label{fig:layers}
\end{figure}

Figure~\ref{fig:layers} illustrates the central difficulty. The same group remains the best choice on both sides of $t_0$, but the oracle selects it only on the left. Step 2 explains why it is hard to recover the group beyond the narrow interval of width $d$ on the right.

Why does such a leader occur with constant probability? Fix a balanced report. We choose $G$ so that a single group lands in the target score interval with probability $\Theta(1/G)$. Even conditional on a score in this interval, the distinguished-subset count has constant probability of lying within $g/2$ of the threshold. The high score shifts the mean of this count by only a constant number of standard deviations (see Lemmas~\ref{lem:score-estimates} and~\ref{lem:subset-counts}).

Each competitor independently reaches $a-2\ell$ with probability $O(1/G)$, so the probability that all competitors stay below it is bounded away from zero. Each of the $G$ groups thus has probability $\Omega(1/G)$ of being the unique leader we seek. These possibilities are disjoint, giving a constant probability overall (see Lemma~\ref{lem:stable-probability}).

\subsection{Step 2. Few queries limit discovery and welfare gains}

Suppose a group's score reaches $b$ at the truthful profile, but its distinguished-subset count exceeds $t_0+d$, where $d=o(g)$. To discover the group, the simulator needs a query that brings the count down to $t_0$ or below while keeping the score high.

A query that changes many reports makes high scores at both profiles unlikely. A query that changes few reports faces a different obstacle. Since both profiles must be balanced, roughly as many reports change in one direction as in the other. Without knowing the distinguished subset, it is hard to cause a large net drop inside it. For any fixed pair of balanced profiles, the probability that a random group meets all the required conditions is small enough to sum over all $G$ groups and the expected query budget (see Lemma~\ref{lem:two-reports}).

What if the simulator learns from previous answers? Remove group $i$ and run the simulator with the same report and random coins. Until the original oracle first returns group $i$, the two executions agree. The query that discovers $i$ must therefore appear on the list produced without it. This list is independent of the missing group, so the fixed-query estimate applies to every entry. The same expected query cap applies to the modified oracle. Consequently, even an adaptive simulator is very unlikely to discover any such group (see Lemma~\ref{lem:adaptive-discovery}).

Could the simulator compensate for its losses by outperforming the oracle elsewhere? The oracle almost always returns a group because we set $b$ low enough to admit many candidates (see Corollary~\ref{cor:nonempty}). To beat that winner, the simulator must find a higher-scoring group that was ineligible at truth. Otherwise the oracle would have preferred it.

Discovery is rare above $t_0+d$. That leaves only the narrow interval $(t_0,t_0+d]$. We choose $d$ so that even among high-scoring groups, the chance of landing in this interval is small enough to offset the total potential gain from all candidates. Bounding each candidate's gain by half its excess score above $b$ gives $\mathbb E U=o(g)$ (see Lemma~\ref{lem:improvements}).

\subsection{Step 3. Dominant-strategy incentives force a welfare deficit}

Return to the leader $S_i$ from Step 1. Fix the group list and the reports outside $K_i$ so that its lead persists throughout the central layers. For each $t$, choose a uniform set of $t$ members of $K_i$ to report high, let the others in $K_i$ report low, and run the simulator. Let $p_t$ be the probability that group $i$ generates the parent of the simulator's output, and let $D_t$ be the expected deficit. Both average over the chosen set and the simulator's coins.

On the lower layers $[t_0-g,t_0-g/2]$, the oracle selects $S_i$. Every other parent costs at least $g/2$ in welfare, so $D_t\ge (g/2)(1-p_t)$. On the upper layers $[t_0+g/2,t_0+g]$, using $S_i$ requires discovering it beyond the narrow interval of Step 2.

Suppose the simulator rarely uses $S_i$ on the upper layers. If it also rarely uses $S_i$ on the lower layers, it already incurs a large deficit by passing up the winner. Otherwise $p_t$ must drop substantially between the two intervals. Why does DSIC make the drop itself costly?

Raise the report of a uniformly chosen low-reporting member of $K_i$. Before the increase, whenever $S_i$ is the parent, the agent receives full service unless the simulator discards some of it. After the increase, any other parent can serve only a small fraction of the high-reporting members of $K_i$. Since the agent's expected service cannot decrease, a drop in the use of $S_i$ beyond what these overlaps can explain forces the simulator to have discarded service on the lower of the two adjacent layers (see Lemma~\ref{lem:adjacent-layers}).

The key is to add up these costs across the central layers. The small overlaps with other groups can account for only a vanishing drop in total. A constant drop therefore forces a sum of layer deficits of order at least $g^2$. Each central layer occurs with probability $\Omega(1/g)$, yielding an expected deficit of $\Omega(g)$.

Averaging over lower and upper endpoints captures both cases, including the one where there is little drop because the simulator already passes up the winner on the lower layers. It also prevents a single exceptional layer from determining the conclusion (see Lemma~\ref{lem:subcube-cost}).

The persistent lead occurs with constant probability, while discovery on the upper layers is rare. Combining the three steps gives $\mathbb E D=\Omega(g)$. Since $\mathbb E U=o(g)$, some fixed oracle forces an expected welfare loss of $\Omega(g)=\Omega(n^{9/50})$.

\section{The random allocation oracle}\label{sec:construction}

Fix a sufficiently large $n$ and a simulator $M$ satisfying the hypotheses of Theorem~\ref{thm:main}. We construct a distribution over deterministic allocation oracles. We first describe how an oracle selects a group to serve, then specify the parameters in Section~\ref{sec:parameters}.

\subsection{Definition of the oracle}\label{sec:oracle-definition}

Sample $G$ independent groups $S_1,\ldots,S_G$, each uniformly distributed over the $m$-element subsets of $[n]$. Within each $S_i$, sample a uniformly random $k$-element subset $K_i$, independently across groups conditional on the groups. We call $K_i$ the \emph{distinguished subset} of $S_i$. The ordered list $\mathcal I=((S_i,K_i))_{i=1}^G$ is drawn once, independently of the truthful valuation profile $V$ and the simulator's internal random coins $\omega$. Unless otherwise specified, probabilities also average over $\mathcal I$.

Each candidate allocation serves one entire group. At report $v$, the \emph{score} of group $i$ and its \emph{distinguished-subset count} are, respectively,
\begin{equation}\label{eq:score-count-definitions}
 s_i(v)=|S_i\cap v|,\qquad t_i(v)=|K_i\cap v|.
\end{equation}
The score ranks the candidates by welfare. Indeed, each member contributes a base value of $1/2$, and each high report contributes an additional $1/2$. Writing $\mathbf 1_{S_i}$ for the incidence vector of $S_i$, we have
\begin{equation}\label{eq:group-welfare}
 u(v)\cdot\mathbf 1_{S_i}=\frac{m+s_i(v)}2.
\end{equation}

We call $v$ \emph{balanced} if the number of high reports lies within $w$ of its mean, i.e.,
\begin{equation}\label{eq:balanced-report}
 \bigl||v|-n/2\bigr|\le w.
\end{equation}
At a balanced report, group $i$ is \emph{eligible} if and only if its score reaches the minimum $b$ and its distinguished-subset count does not exceed the threshold $t_0$:
\begin{equation}\label{eq:eligibility}
 s_i(v)\ge b,\qquad t_i(v)\le t_0.
\end{equation}

\par\medskip
\noindent\begin{minipage}{\textwidth}
\hrule\smallskip
\paragraph{Oracle evaluation.}
The deterministic oracle associated with the sampled list, denoted by $A_{\mathcal I}$, acts as follows.
\begin{enumerate}[leftmargin=*,label=\arabic*.]
\item On an unbalanced report, return the zero allocation.
\item On a balanced report, determine all eligible indices using~\eqref{eq:eligibility}. If there is no eligible index, return the zero allocation.
\item Otherwise, choose an eligible group of maximum score, breaking ties by the smallest index, and return its incidence vector.
\end{enumerate}
\smallskip\hrule
\end{minipage}\par\medskip
The simulator observes only the allocation vector. Once $\mathcal I$ is fixed, $A_{\mathcal I}$ is deterministic. We impose no efficiency requirement on its representation or evaluation.

For the analysis only, define the \emph{deletion oracle} $A_{-i}$ by removing the pair $(S_i,K_i)$ from $\mathcal I$ and applying the same rule with the remaining indices in their original order. For every fixed list, $A_{-i}$ is a deterministic binary allocation oracle. The query bound in Theorem~\ref{thm:main} therefore gives
\begin{equation}\label{eq:deletion-cost}
 \mathbb E_{V,\omega}\bigl[N^{A_{-i}}(V,\omega)\bigr]\le Q.
\end{equation}

\subsection{Parameters and their roles}\label{sec:parameters}

Recall $h$ and $Q$ from~\eqref{eq:main-parameters}. We choose the group size $m$ and distinguished-subset size $k$ so that the typical fluctuation $g=\sqrt{k}$ in the distinguished-subset count matches the scale of gaps between the highest group scores. We take enough groups to see scores well above the mean $m/2$. With natural logarithms, set
\begin{equation}\label{eq:construction-sizes}
 L=\log h,\qquad m=h^{20},\qquad k=h^{18},\qquad
 g=h^9,\qquad G=\left\lceil h\exp(2h^2)\right\rceil.
\end{equation}

The reference score $a$ locates the upper tail where a single group has probability of order $1/G$ of reaching that score. We set $b$ slightly below $a$ so that a typical report has many eligible candidates. The threshold $t_0$ splits the typical counts in $K_i$ at their mean. The balance width $w$ allows typical truthful reports while restricting the queries that can return a group. Two further parameters enter only the analysis. We use $\ell$ to bound $|K_i\cap S_j|$ for $i\ne j$ and $d$ to distinguish counts just above $t_0$ from those for which discovery is unlikely. Set
\begin{equation}\label{eq:construction-thresholds}
\begin{split}
 a&=m/2+h^{11},\qquad
 b=\left\lceil a-g\log L\right\rceil,\qquad
 t_0=k/2,\\
 w&=\sqrt n\log n,\qquad
 \ell=h^3,\qquad
 d=g/L^6.
\end{split}
\end{equation}
All count intervals contain only integers. Since $h$ is even, $a,t_0$ and $g/2$ are integers. By~\eqref{eq:main-parameters} and~\eqref{eq:construction-sizes},
\begin{equation}\label{eq:construction-scales}
 g^2=k,\qquad h^{50}\le n<(h+2)^{50}.
\end{equation}
It follows from~\eqref{eq:construction-scales} that
\begin{equation}\label{eq:construction-asymptotics}
 h\sim n^{1/50},\qquad \log n=\Theta(L).
\end{equation}
We will use the sampling estimates
\begin{equation}\label{eq:basic-parameter-estimates}
 k=o(w),\qquad
 \frac{m^2}{n}\le h^{-10},\qquad
 \frac{mw}{n}=O(h^{-5}\log n),\qquad
 \frac{km}{n}\le h^{-12}.
\end{equation}
Indeed, $k/w\le h^{-7}/\log n$, $m^2/n\le h^{40-50}$, $mw/n=h^{20}\log n/\sqrt n\le h^{-5}\log n$, and $km/n\le h^{38-50}$ by~\eqref{eq:construction-scales}.
All asymptotic constants are independent of the simulator. We write $n^{-\omega(1)}$ for a nonnegative quantity that is eventually smaller than every fixed inverse power of $n$.

\section{Score and subset-count estimates}\label{sec:probability-estimates}

Fix an arbitrary balanced report $v$. In Lemmas~\ref{lem:score-estimates} and~\ref{lem:subset-counts}, the only randomness comes from a fresh pair $(S,K)$, and the bounds hold with the same constants for every balanced $v$. Write $s=|S\cap v|$ and $t=|K\cap v|$.

We first estimate how often a random group scores near the reference score $a$ and how far its score can exceed the eligibility minimum $b$.

\begin{lemma}[Score estimates]\label{lem:score-estimates}
Let $j=a+zg$ be an integer with $z\in\mathbb R$ and $|z|\le 5+\log L$. Then
\begin{equation}\label{eq:score-local}
 \Pr(s=j)=\Theta\!\left(\frac{e^{-4z}}{gG}\right).
\end{equation}
Furthermore, writing $x_+=\max\{x,0\}$ for $x\in\mathbb R$, we have
\begin{equation}\label{eq:score-tails}
 \Pr(s\ge b)=O(L^4/G),\qquad
 \mathbb E[(s-b)_+]=O(gL^4/G),\qquad
 \Pr(s\ge a-2\ell)=O(1/G).
\end{equation}
\end{lemma}

\begin{proof}
We first prove~\eqref{eq:score-local}. Write $N=|v|$, $(x)_r=\prod_{u=0}^{r-1}(x-u)$ and $B_j=2^{-m}\binom mj$. Sampling $m$ agents without replacement gives
\begin{equation}\label{eq:hypergeometric-comparison}
 \frac{\Pr(s=j)}{B_j}
 =2^m\frac{(N)_j(n-N)_{m-j}}{(n)_m}.
\end{equation}
For $x\ge n/3$ and $0\le r\le m$,
\[
 \log (x)_r=r\log x+\sum_{u=0}^{r-1}\log(1-u/x)
 =r\log x+O(r^2/n).
\]
Since $|N-n/2|\le w=o(n)$, applying this expansion to~\eqref{eq:hypergeometric-comparison} gives, uniformly for $0\le j\le m$,
\begin{equation}\label{eq:uniform-binomial-comparison}
\begin{aligned}
 \log\frac{\Pr(s=j)}{B_j}
 &=j\log\frac{2N}{n}+(m-j)\log\frac{2(n-N)}n+O(m^2/n)\\
 &=O(mw/n+m^2/n)=o(1)
\end{aligned}
\end{equation}
by~\eqref{eq:basic-parameter-estimates}. This comparison also applies to the tails.

For $j$ in the stated window, set $\Delta=j-m/2=h^{11}+zg$ and $x=\Delta/m=o(1)$. Since
\[
 (1/2+x)\log(1+2x)+(1/2-x)\log(1-2x)
 =2x^2+O(x^4),
\]
Stirling's formula gives
\begin{equation}\label{eq:binomial-stirling}
 B_j=\Theta(m^{-1/2})
       \exp\!\left(-\frac{2\Delta^2}{m}
                    +O(\Delta^4/m^3)\right).
\end{equation}
By~\eqref{eq:construction-sizes},
\begin{equation}\label{eq:score-exponent}
 \frac{\Delta^4}{m^3}=O(h^{-16}),\qquad
 \frac{2\Delta^2}{m}=2h^2+4z+\frac{2z^2}{h^2}.
\end{equation}
Now $z^2/h^2=o(1)$ and $gG\sim h^{10}e^{2h^2}$. Combining~\eqref{eq:uniform-binomial-comparison}--\eqref{eq:score-exponent} gives
\[
 \Pr(s=j)=\Theta(h^{-10}e^{-2h^2-4z})
 =\Theta\!\left(\frac{e^{-4z}}{gG}\right).
\]

To prove~\eqref{eq:score-tails}, observe that for $b\le j<m$,
\begin{equation}\label{eq:tail-ratio}
 1-\frac{B_{j+1}}{B_j}=\frac{2j+1-m}{j+1}
 \ge\frac{2b-m}{m}=\Theta(1/g).
\end{equation}
Thus $B_{j+r}\le B_j e^{-cr/g}$ for an absolute $c>0$ and $0\le r\le m-j$.
Since $(b-a)/g=-\log L+O(1/g)$ and $2\ell/g=2h^{-6}$, the local estimate gives $B_b=O(L^4/(gG))$ and $B_{a-2\ell}=O(1/(gG))$. For $j\in\{b,a-2\ell\}$, both at least $b$ for large $n$,~\eqref{eq:uniform-binomial-comparison} now yields
\[
 \Pr(s\ge j)\le 2B_j\sum_{r\ge0}e^{-cr/g}=O(gB_j),\qquad
 \mathbb E[(s-b)_+]\le 2B_b\sum_{r\ge0}r e^{-cr/g}=O(g^2B_b).
\]
Substituting the two starting masses proves~\eqref{eq:score-tails}.
\end{proof}

We next bound the probability of each distinguished-subset count conditional on the group score.

\begin{lemma}[Distinguished-subset counts]\label{lem:subset-counts}
For integers $b\le j\le 3m/4$ and $0\le r\le k$,
\begin{equation}\label{eq:subset-upper}
 \Pr(t=r\mid s=j)=O(1/g).
\end{equation}
Furthermore, for integers $j,r$ satisfying $b\le j\le a+4g$ and $|r-t_0|\le g$,
\begin{equation}\label{eq:subset-local}
 \Pr(t=r\mid s=j)=\Theta(1/g).
\end{equation}
\end{lemma}

\begin{proof}
Let $p=j/m$ and write $\beta_{N,p}(r)=\binom Nr p^r(1-p)^{N-r}$ for the binomial mass, taken to be zero outside $[0,N]$. Conditional on $s=j$, the $k$ members of $K$ are sampled from a group with exactly $j$ high reports. Hence
\begin{equation}\label{eq:subset-binomial-ratio}
 \Pr(t=r\mid s=j)
 =\frac{\binom kr\binom{m-k}{j-r}}{\binom mj}
 =\frac{\beta_{k,p}(r)\,\beta_{m-k,p}(j-r)}{\beta_{m,p}(j)}.
\end{equation}
For $p\in[1/2,3/4]$ and $|r-Np|=O(\sqrt N)$, put $x=r/N$. Stirling's formula gives
\[
 \beta_{N,p}(r)=
 \frac{1+O(N^{-1})}{\sqrt{2\pi N x(1-x)}}\exp\!\bigl(-N f_p(x)\bigr),
 \qquad f_p(x)=x\log\frac xp+(1-x)\log\frac{1-x}{1-p}.
\]
Here $f_p(p)=f'_p(p)=0$ and $f''_p(x)=1/(x(1-x))=O(1)$ in this range, so $Nf_p(x)=O(N(x-p)^2)=O(1)$. Thus $\beta_{N,p}(r)=\Theta(N^{-1/2})$ near the mean. A mode is $\lfloor(N+1)p\rfloor$, so the upper bound holds for every $r$.

For $b\le j\le 3m/4$ we have $p\in[1/2,3/4]$. Since $j=mp$ and $m-k\sim m$,~\eqref{eq:subset-binomial-ratio} gives
\[
 \Pr(t=r\mid s=j)
 \le O\!\left(\frac{\sqrt m}{\sqrt k\sqrt{m-k}}\right)=O(1/g).
\]
For $b\le j\le a+4g$, use~\eqref{eq:construction-thresholds} to obtain
\begin{equation}\label{eq:subset-mean}
 kp=t_0+\frac{k}{m}(j-m/2)
    =t_0+g+O\!\left(\frac{g(1+\log L)}{h^2}\right).
\end{equation}
If $|r-t_0|\le g$, then
\[
 |r-kp|\le g+|kp-t_0|=O(\sqrt k),\qquad
 |(j-r)-(m-k)p|=|r-kp|=O(\sqrt{m-k}).
\]
Both numerator factors in~\eqref{eq:subset-binomial-ratio} are therefore within the range of the matching lower bound. This proves~\eqref{eq:subset-local}.
\end{proof}

\subsection{Nonempty answers and small intersections}\label{sec:nonempty-overlap}

The two estimates together show that a truthful profile almost always admits an eligible group.

\begin{corollary}[Nonempty allocation]\label{cor:nonempty}
For a random list and a truthful valuation profile,
\begin{equation}\label{eq:empty-answer}
 \Pr_{\mathcal I,V}(A_{\mathcal I}(V)=0)=n^{-\omega(1)}.
\end{equation}
\end{corollary}
\begin{proof}
Fix a balanced $v$. By~\eqref{eq:score-local} and~\eqref{eq:subset-local}, the probability that a single pair is eligible is at least
\[
 \sum_{j=b}^{b+g}\Pr(s=j)
 \sum_{r=t_0-g}^{t_0}\Pr(t=r\mid s=j)
 =\Theta\!\left(g\frac{L^4}{gG}\cdot g\frac1g\right)
 =\Theta(L^4/G),
\]
since $(j-a)/g=-\log L+O(1)$ throughout this interval. The $G$ pairs are independent, so $\Pr_{\mathcal I}(A_{\mathcal I}(v)=0)\le \exp(-\Omega(L^4))$. By Hoeffding's inequality~\cite{Hoeffding63},
\[
 \Pr(V\text{ is unbalanced})\le 2e^{-2w^2/n}=2e^{-2\log^2 n}.
\]
Both bounds are $n^{-\omega(1)}$ by~\eqref{eq:construction-asymptotics}.
\end{proof}

We also need changes to the reports in $K_i$ to have little effect on the scores of competing groups.

\begin{corollary}[Small intersections]\label{cor:intersections}
Define the event
\begin{equation}\label{eq:overlap-event}
 \mathcal B=\bigl\{|K_i\cap S_j|\le\ell\text{ for all } i\ne j\bigr\}.
\end{equation}
Then $\Pr_{\mathcal I}(\mathcal B)=1-o(1)$.
\end{corollary}
\begin{proof}
For $i\ne j$, condition on $K_i$. The probability that $S_j$ contains a fixed set of $\ell$ members of $K_i$ is
\[
 \prod_{r=0}^{\ell-1}\frac{m-r}{n-r}\le (m/n)^\ell.
\]
A union bound over these subsets and ordered pairs gives
\begin{equation}\label{eq:overlap-probability}
 \Pr(\mathcal B^c)
 \le G^2\binom{k}{\ell}(m/n)^\ell
 \le G^2\left(\frac{ekm}{\ell n}\right)^\ell
 =o(1).
\end{equation}
Indeed, by~\eqref{eq:construction-sizes} and~\eqref{eq:basic-parameter-estimates},
\[
 2\log G+\ell\log\frac{ekm}{\ell n}
 \le 4h^2+O(\log h)+h^3(1-15\log h)\longrightarrow-\infty.
\]
\end{proof}

\section{Discovering a group above its eligibility threshold}\label{sec:discovery}

A group that is ineligible at the truthful report might still be returned at another query. We first ask how likely a single fixed query is to restore eligibility when the distinguished-subset count at truth exceeds $t_0+d$. Recall from~\eqref{eq:construction-thresholds} that $b$ is the score minimum, $t_0=k/2$ is the eligibility threshold, and $d=g/L^6$. To handle adaptive queries we use the deletion oracle $A_{-i}$ from Section~\ref{sec:oracle-definition}, which removes $(S_i,K_i)$ from the list.

For a fresh pair $(S,K)$, write $s(v)$ and $t(v)$ for the two counts at a report $v$, using the definitions in~\eqref{eq:score-count-definitions} without an index.

\begin{lemma}[Two fixed reports]\label{lem:two-reports}
For any two fixed balanced reports $v$ and $y$,
\begin{equation}\label{eq:two-reports}
 \Pr\bigl(s(v)\ge b,\ t(v)>t_0+d,\ s(y)\ge b,\ t(y)\le t_0\bigr)
 \le G^{-1}\exp(-h^{3/5}).
\end{equation}
\end{lemma}

\begin{proof}
Write $\rho=|v\mathbin{\triangle}y|/n$. If the reports are far apart, it is unlikely that both scores reach $b$. If they are close, it is unlikely that the distinguished-subset count falls by more than $d$.

We use Bernstein's inequality for independent summands~\cite{BLM13}. If their total variance is at most $\sigma^2$ and each centered summand has absolute value at most $M_0$, then a one-sided deviation of positive size $D_*$ has probability at most
\begin{equation}\label{eq:bernstein-form}
 \exp\!\left(-\frac{D_*^2}{2\sigma^2+2M_0D_*/3}\right).
\end{equation}
We apply this bound to sampling with replacement. Conditioning on no repeated indices restores sampling without replacement, at a cost of at most a factor of two in probability. Indeed, for $m$ draws from $[n]$ the collision probability is at most $\binom m2/n=o(1)$ by~\eqref{eq:basic-parameter-estimates}. For $k$ draws split between two disjoint populations of size at least $n/3$ each, the corresponding bound is $3\binom k2/n=o(1)$.

\paragraph{Reports far apart ($\rho\ge 1/h$).}
For a uniform coordinate $R_0\in[n]$, let
\[
 Z=\mathbf 1_{\{R_0\in v\}}+\mathbf 1_{\{R_0\in y\}}.
\]
By balance and the identity $(Z-1)^2=\mathbf 1_{\{R_0\notin v\mathbin{\triangle}y\}}$,
\begin{equation}\label{eq:far-moments}
 \mathbb EZ\le 1+2w/n,\qquad
 \operatorname{Var}Z\le\mathbb E[(Z-1)^2]=1-\rho.
\end{equation}
For both group scores to reach the eligibility minimum $b$, the sum of $m$ copies of $Z$ must exceed its mean by at least
\[
 2b-m\mathbb EZ\ge 2h^{11}-2g\log L-2mw/n=:D_0.
\]
By~\eqref{eq:basic-parameter-estimates}, $D_0\sim 2h^{11}>0$. Expanding the numerator and denominator in Bernstein's bound gives
\begin{align*}
 D_0^2/(2m)&=2h^2-4\log L+o(1),\\
 (2m(1-1/h)+4D_0/3)/(2m)&=1-1/h+O(h^{-9}).
\end{align*}
Consequently, for sufficiently large $h$,
\begin{equation}\label{eq:far-exponent}
 \frac{D_0^2}{2m(1-1/h)+4D_0/3}
 =2h^2+2h+O(1+\log L)\ge 2h^2+h.
\end{equation}
Since $|Z-\mathbb EZ|\le2$, applying~\eqref{eq:bernstein-form} with~\eqref{eq:far-moments} and~\eqref{eq:far-exponent} yields
\begin{equation}\label{eq:far-probability}
 \Pr\bigl(s(v)\ge b,\ s(y)\ge b\bigr)
 \le 2\exp\!\left(-\frac{D_0^2}{2m(1-1/h)+4D_0/3}\right)
 \le 2e^{-2h^2-h}.
\end{equation}
Since $\log G=2h^2+\log h+o(1)$, the last bound is at most $G^{-1}e^{-h^{3/5}}$.

\paragraph{Reports close together ($\rho<1/h$).}
Condition on both counts at $v$, with the distinguished-subset count strictly above the threshold plus $d$, and denote that conditioned count by $t$. Do not condition on the identities of the group members. Permutations within $v$ and within its complement preserve these counts and act transitively on the possible distinguished subsets. Therefore, even after conditioning on the group score, the distinguished subset consists of independent uniform subsets of sizes $t$ and $k-t$ from these two populations. Equivalently, every subset with these two sizes has the same number of possible extensions to a group with the prescribed score.

Let $r$ be the fraction of high coordinates at $v$ that become low at $y$, and let $q$ be the fraction of low coordinates at $v$ that become high at $y$. Thus
\[
 r=\frac{|v\setminus y|}{|v|},\qquad
 q=\frac{|y\setminus v|}{n-|v|}.
\]
By balance, $\min\{|v|,n-|v|\}\ge n/3$. Thus $r+q\le 3\rho$, and
\[
 r-q=\frac{2}{n}(|v|-|y|)+O(w/n)=O(w/n).
\]
In particular,
\begin{equation}\label{eq:near-switch-probabilities}
 r+q\le 3/h,\qquad |r-q|=O(w/n).
\end{equation}
With replacement, the count at $y$ is the sum of $t$ independent Bernoulli variables of mean $1-r$ and $k-t$ independent Bernoulli variables of mean $q$, all mutually independent. Since $kw/(nd)\le h^{-16}L^6\log n=o(1)$, its mean $\mu=t(1-r)+(k-t)q$ satisfies
\begin{equation}\label{eq:near-mean}
 \mu-t_0=(t-t_0)(1-r-q)+\frac{k(q-r)}2\ge d/2.
\end{equation}
Here we used $t-t_0>d$ and~\eqref{eq:near-switch-probabilities}. Its variance is
\[
 \sigma^2=tr(1-r)+(k-t)q(1-q)\le k(r+q)\le 3k/h.
\]
By~\eqref{eq:bernstein-form} and~\eqref{eq:near-mean}, after conditioning on distinct draws,
\begin{equation}\label{eq:near-probability}
 \Pr(t(y)\le t_0\mid s(v),t(v))
 \le 2\exp\!\left(-\Omega\!\left(\frac{d^2}{k/h+d}\right)\right)
 =2\exp(-\Omega(h/L^{12})),
\end{equation}
where $d^2=k/L^{12}$ and $d=o(k/h)$. This holds for every pair of conditioned counts with $t(v)>t_0+d$. Dropping the score constraint at $y$ and using~\eqref{eq:score-tails}, the probability in~\eqref{eq:two-reports} is at most
\[
 O(L^4/G)\exp(-\Omega(h/L^{12}))\le G^{-1}e^{-h^{3/5}},
\]
since $h^{2/5}/L^{12}\to\infty$.
\end{proof}

We now draw the truthful profile $V$ at random and return to the expected query cap $Q=\exp(\sqrt h)$ in~\eqref{eq:main-parameters}. The simulator \emph{discovers} group $i$ if an oracle answer is generated by $i$, even though the answer reveals only the allocation. The next lemma bounds the probability of discovering, at any point in the execution, a group that meets the score minimum $b$ at truth but has more than $t_0+d$ high reports in its distinguished subset.

\begin{lemma}[Adaptive discovery]\label{lem:adaptive-discovery}
Let $\mathcal F$ be the event that the truthful report is balanced and some answer observed during the execution is generated by an index $i$ satisfying
\[
 s_i(V)\ge b,\qquad t_i(V)>t_0+d.
\]
Then
\begin{equation}\label{eq:adaptive-discovery}
 \Pr(\mathcal F)\le Q\exp(-h^{3/5})=n^{-\omega(1)}.
\end{equation}
\end{lemma}

\begin{proof}
Fix an index $i$, the truthful report, all pairs except the one with that index, and the simulator's internal coins. Run the simulator against $A_{-i}$. The entire resulting query list, including calls during preprocessing and payment computation, is independent of the missing pair. Couple the original execution to this one by using the same tape.

Until the first original answer generated by index $i$, the answers in the two executions agree. A winning index other than $i$ still wins after deletion, and an empty answer stays empty. Thus the two executions make the same decisions, including stopping decisions, up to the first such answer. If it occurs, its query belongs to the deletion list. The generating index is only used in the analysis. An identical allocation vector generated by another index does not invalidate this implication.

For a balanced $V$ and a balanced query $y$ on this list, Lemma~\ref{lem:two-reports} bounds the probability of the four required conditions by $G^{-1}e^{-h^{3/5}}$. An unbalanced query returns zero. Thus, writing $\mathcal I_{-i}$ for the remaining pairs and $N_{-i}$ for the length of the deletion list, a union bound gives
\[
 \Pr(\mathcal F_i\mid\mathcal I_{-i},V,\omega)
 \le N_{-i}G^{-1}e^{-h^{3/5}},
\]
where $\mathcal F_i$ is the event in the statement with witness $i$. For unbalanced $V$, this event is empty. The fixed-query bound applies because the deletion list is independent of $(S_i,K_i)$.

For every fixed $\mathcal I_{-i}$,~\eqref{eq:deletion-cost} gives $\mathbb E_{V,\omega}N_{-i}\le Q$, so this list is finite almost surely. Averaging and summing over all indices gives
\[
 \Pr(\mathcal F)\le\sum_{i=1}^G\Pr(\mathcal F_i)
 \le Qe^{-h^{3/5}}=\exp(\sqrt h-h^{3/5})=n^{-\omega(1)}
\]
by~\eqref{eq:construction-asymptotics}.
\end{proof}

\section{Accounting for discarded service and improvements}\label{sec:accounting}

Fix a realization of the simulator's execution at report $v$, and let $X$ denote its output. By~\eqref{eq:domination}, if $X\ne0$, at least one observed oracle allocation dominates $X$ coordinatewise. Choose the first such answer $P$. We call $P$ the \emph{parent allocation} of $X$ and denote by $J_P$ the index of the group that generated this answer. If $X=0$, set $P=0$ and $J_P=0$.

Let $H$ denote the oracle's welfare at report $v$ and $R$ the welfare of the full parent allocation evaluated at the same report:
\begin{equation}\label{eq:welfare-variables}
 H=u(v)\cdot A_{\mathcal I}(v),\qquad R=u(v)\cdot P.
\end{equation}
Define the \emph{deficit} $D$ and \emph{improvement} $U$ by
\begin{equation}\label{eq:deficit-improvement}
 D=(H-R)_++u(v)\cdot(P-X),\qquad U=(R-H)_+.
\end{equation}
Both are nonnegative, and
\begin{equation}\label{eq:welfare-decomposition}
\begin{aligned}
 D-U&=(H-R)_+-(R-H)_++u(v)\cdot(P-X)\\
    &=H-R+u(v)\cdot(P-X)=H-u(v)\cdot X.
\end{aligned}
\end{equation}
Thus $D$ counts all welfare lost through discarded service, even when the parent allocation improves on the oracle at report $v$ (i.e., $R>H$).

The oracle need not maximize welfare over its entire range. The following lemma bounds the expected improvement from allocations the simulator can actually observe.

\begin{lemma}[Observable improvements]\label{lem:improvements}
The expected improvement satisfies
\begin{equation}\label{eq:small-improvement}
 \mathbb E U=o(g),
\end{equation}
where the expectation is over the random list $\mathcal I$, the truthful valuation profile $V$, and the simulator's internal randomness $\omega$.
\end{lemma}

\begin{proof}
Let $E=\{A_{\mathcal I}(V)=0\}\cup\mathcal F$. By Corollary~\ref{cor:nonempty} and Lemma~\ref{lem:adaptive-discovery},
\[
 \mathbb E[U\mathbf 1_E]\le n\Pr(E)=n^{-\omega(1)}.
\]
Outside $E$, the truthful report is balanced and its winner has score at least $b$. If $U>0$, then the parent group $i$ has strictly higher score by~\eqref{eq:group-welfare}. It must be ineligible at $V$, since the oracle chooses a highest-scoring eligible group. As $\mathcal F$ did not occur,
\begin{equation}\label{eq:improvement-strip}
 t_0<t_i(V)\le t_0+d.
\end{equation}
In this case $U\le (s_i(V)-b)_+/2$. We may therefore sum this upper bound over all groups satisfying~\eqref{eq:improvement-strip}.

Fix a balanced report $v$ and write $s=|S\cap v|$ and $t=|K\cap v|$ for a fresh pair $(S,K)$. The score $s$ counts high reports in a sample of $m$ agents drawn without replacement. Since $p=|v|/n\le 1/2+w/n\le 5/8$ for large $n$, Hoeffding's inequality for sampling without replacement~\cite{Hoeffding63} gives
\[
 \Pr(s>3m/4)\le \exp\!\left(-2m(3/4-p)^2\right)\le e^{-m/32}.
\]
The expected contribution from all such groups is at most $Gm e^{-m/32}=o(1)$ since $\log G=O(h^2)=o(m)$. For $b\le j\le 3m/4$, using $d=g/L^6$ and $L=\log h$ from~\eqref{eq:construction-sizes}--\eqref{eq:construction-thresholds}, we obtain from~\eqref{eq:subset-upper}
\[
 \Pr(t_0<t\le t_0+d\mid s=j)
 =\sum_{r=t_0+1}^{\lfloor t_0+d\rfloor}\Pr(t=r\mid s=j)
 =O(d/g)=O(L^{-6}).
\]
By~\eqref{eq:score-tails}, the remaining contribution is at most
\begin{equation}\label{eq:gain-bound}
 O(GL^{-6})\,\mathbb E[(s-b)_+]=O(g/L^2)=o(g).
\end{equation}
These estimates hold uniformly in $v$, so averaging over $V$ proves~\eqref{eq:small-improvement}.
\end{proof}

\section{A fixed group on central layers}\label{sec:central-layers}

Recall from~\eqref{eq:eligibility} that at a balanced report $v$, group $S_i$ is eligible if and only if
\[
 s_i(v)\ge b\qquad\text{and}\qquad t_i(v)\le t_0,
\]
where $t_0=k/2$ is the eligibility threshold. We identify conditions on the reports of agents outside $K_i$ under which $S_i$ maintains a substantial score advantage over every competitor whenever the number of high reports in $K_i$ is within $g$ of $t_0$.

Recall from~\eqref{eq:construction-thresholds} that $w=\sqrt n\log n$ is the balance width, $a=m/2+h^{11}$ is the reference score, and $\ell=h^3$ bounds the intersections on $\mathcal B$.

\begin{definition}[Outside reports and the event $I_i$]\label{def:outside}
Write $W_i=V\setminus K_i$ for the \emph{outside reports}, represented by the set of agents outside $K_i$ who report high. Recall the small-intersection event $\mathcal B$ from~\eqref{eq:overlap-event}. Define $I_i$ to be the event that the following three conditions hold simultaneously:
\begin{enumerate}[label=(\roman*),leftmargin=*]
 \item \emph{Balance and small intersections.} $\mathcal B$ holds and
 $\bigl||W_i|-n/2\bigr|\le w-k$.
 \item \emph{Score of group $i$.} At the threshold, the score exceeds the reference score $a$ by at least $2g$, i.e., $s_i(W_i)+t_0\ge a+2g$.
 \item \emph{Competing scores.} For each $j\ne i$, $s_j(W_i)+\ell<a$, where $\ell$ bounds the number of members of $K_i$ in $S_j$ on $\mathcal B$.
\end{enumerate}
\end{definition}

The event $I_i$ depends only on $\mathcal I$ and $W_i$. Once these are fixed, the reports in $K_i$ remain independent fair bits. For $J\subseteq K_i$, let $v_J=W_i\cup J$ be the report at which precisely the members of $J$ report high in $K_i$. The reports with $|J|=t$ form \emph{layer} $t$, and $T_i=t_i(V)$ is the truthful layer. Define the central layers $C$ and their lower and upper intervals $C_-$ and $C_+$ by
\begin{equation}\label{eq:layer-intervals}
 C=[t_0-g,t_0+g],\qquad
 C_-=[t_0-g,t_0-g/2],\qquad
 C_+=[t_0+g/2,t_0+g].
\end{equation}

The following claim shows that the same group maintains its lead throughout the central layers, even when it ceases to be eligible.

\begin{claim}[Consequences of $I_i$]\label{cl:separation}
On $I_i$, for every $J\subseteq K_i$ with $|J|\in C$, the report $v_J$ is balanced and
\begin{equation}\label{eq:score-separation}
 s_i(v_J)\ge a+g,\qquad s_j(v_J)<a\quad(j\ne i).
\end{equation}
If also $|J|\le t_0$, the oracle selects group $i$. Moreover, the events $I_i\cap\{T_i\in C\}$ are pairwise disjoint.
\end{claim}
\begin{proof}
By condition (i), $\bigl||v_J|-n/2\bigr|\le w-k+|J|\le w$. Since $|J|\ge t_0-g$, conditions (ii) and (iii) give
\begin{align*}
 s_i(v_J)&=s_i(W_i)+|J|\ge a+2g-g=a+g,\\
 s_j(v_J)&\le s_j(W_i)+|S_j\cap K_i|\le s_j(W_i)+\ell<a\quad(j\ne i).
\end{align*}
Thus $i$ has the highest score and meets the minimum $b$. When $|J|\le t_0$, it is eligible and wins. At the truthful report each event $I_i\cap\{T_i\in C\}$ requires $i$ to be the unique group scoring above $a$, proving disjointness.
\end{proof}

We now show that the conditions guaranteeing this persistent lead occur with substantial probability over the list and the outside reports.

\begin{lemma}[Occurrence of separated groups]\label{lem:stable-probability}
There is an absolute positive constant $c_0$ such that
\begin{equation}\label{eq:stable-probability}
 \sum_{i=1}^G\Pr(I_i)\ge c_0.
\end{equation}
\end{lemma}

\begin{proof}
Condition on a truthful report with high set $v$ satisfying
\[
 \bigl||v|-n/2\bigr|\le w/2.
\]
This stronger balance condition leaves room for removing a distinguished subset. It holds for the truthful report with probability tending to one, by Hoeffding's inequality. For each index $i$, consider the witness consisting of
\begin{equation}\label{eq:stable-witness}
 a+3g\le s_i(v)\le a+4g,\qquad
 |t_i(v)-t_0|\le g/2,\qquad
 s_j(v)<a-2\ell\quad\text{for every other }j.
\end{equation}
Call this event $E_i(v)$. By~\eqref{eq:score-local} and~\eqref{eq:subset-local}, the probability that pair $i$ meets the first two requirements is
\[
 \sum_{j=a+3g}^{a+4g}\Pr(s=j)
 \sum_{|r-t_0|\le g/2}\Pr(t=r\mid s=j)
 =\Theta\!\left(g\frac1{gG}\cdot g\frac1g\right)=\Theta(1/G).
\]
Independently, by~\eqref{eq:score-tails}, for an absolute constant $C_2>0$,
\[
 \Pr\bigl(\text{all other scores are below }a-2\ell\bigr)
 \ge (1-C_2/G)^{G-1}=\Omega(1).
\]
Hence $\Pr(E_i(v))=\Omega(1/G)$. These events are mutually exclusive, since each requires all competing scores to be below $a-2\ell$. By Corollary~\ref{cor:intersections},
\[
 \Pr_{\mathcal I}\!\left(\mathcal B\cap\bigcup_i E_i(v)\right)
 \ge \sum_i\Pr_{\mathcal I}(E_i(v))-\Pr_{\mathcal I}(\mathcal B^c)=\Omega(1).
\]
On $\mathcal B\cap E_i(v)$, the outside reports $W_i=v\setminus K_i$ satisfy
\begin{align*}
 \bigl||W_i|-n/2\bigr|&\le w/2+k\le w-k,\\
 s_i(W_i)+t_0&=s_i(v)-t_i(v)+t_0\ge a+3g-g/2\ge a+2g,\\
 s_j(W_i)+\ell&\le s_j(v)+\ell<a-\ell\quad(j\ne i),
\end{align*}
where $k=o(w)$ by~\eqref{eq:basic-parameter-estimates}. Thus $I_i$ holds. Averaging over $V$ gives $\sum_i\Pr(I_i)\ge\Pr(\bigcup_i I_i)=\Omega(1)$.
\end{proof}

\section{Incentive compatibility across adjacent layers}\label{sec:layer-propagation}

Fix an instance $\mathcal I$ and the reports $W_i=V\setminus K_i$ of the agents outside $K_i$ such that $I_i$ holds (Definition~\ref{def:outside}). Recall that $v_J=W_i\cup J$ for $J\subseteq K_i$. As in Section~\ref{sec:accounting}, $J_P$ is the index generating the parent of the simulator's output, with $J_P=0$ for a zero output, and $D$ is the deficit in~\eqref{eq:deficit-improvement}.

For $0\le t\le k$, let $\Pr_t$ and $\mathbb E_t$ average over a uniform $t$-element subset $J$ of $K_i$ and the simulator's internal randomness at $v_J$. Write $X_r(v_J)$ for the realized service to agent $r$. Define
\begin{equation}\label{eq:layer-quantities}
\begin{split}
 p_t&=\Pr_t(J_P=i),\qquad D_t=\mathbb E_tD,\\
 z_t&=\mathbb E_t\!\left[
       \mathbf 1_{\{J_P=i\}}
       \sum_{r\in K_i\setminus J}(1-X_r(v_J))
       \right].
\end{split}
\end{equation}
Here $p_t$ is the probability that group $i$ is the parent, and $D_t$ is the expected deficit. The quantity $z_t$ counts expected service discarded from low-reporting members of $K_i$, with zero contribution from executions in which the parent is not group $i$.

The deficit controls both discarded service and the probability of choosing a different parent when group $i$ wins.

\begin{claim}[Deficit and discarded service]\label{cl:cost}
On every layer,
\begin{equation}\label{eq:discard-bound}
 z_t\le 2D_t.
\end{equation}
On the eligible side of the central interval,
\begin{equation}\label{eq:lower-layer-use}
 1-p_t\le 2D_t/g\qquad(t\in C,\ t\le t_0).
\end{equation}
\end{claim}
\begin{proof}
When $J_P=i$, the parent serves every member of $K_i$. Each discarded unit of service to a low-reporting member costs $1/2$ in welfare. By~\eqref{eq:deficit-improvement},
\[
 D_t\ge\mathbb E_t[u(v_J)\cdot(P-X)]\ge z_t/2.
\]
For $t\in C$ with $t\le t_0$, Claim~\ref{cl:separation} says group $i$ wins. Every other group has welfare at least $g/2$ below the winner by~\eqref{eq:score-separation} and~\eqref{eq:group-welfare}. The zero allocation also loses at least $m/2\ge g/2$. Thus $D_t\ge (g/2)\Pr_t(J_P\ne i)=(g/2)(1-p_t)$.
\end{proof}

DSIC guarantees monotonicity of each agent's expected service, but the probabilities $p_t$ need not be monotone. We next bound how much $p_t$ can decrease between consecutive layers.

\begin{lemma}[Adjacent layers]\label{lem:adjacent-layers}
For each integer $t$ from one through $k$,
\begin{equation}\label{eq:adjacent-layers}
 p_{t-1}-p_t\le \frac{\ell}{t}
                  +\frac{2D_{t-1}}{k-t+1}.
\end{equation}
\end{lemma}

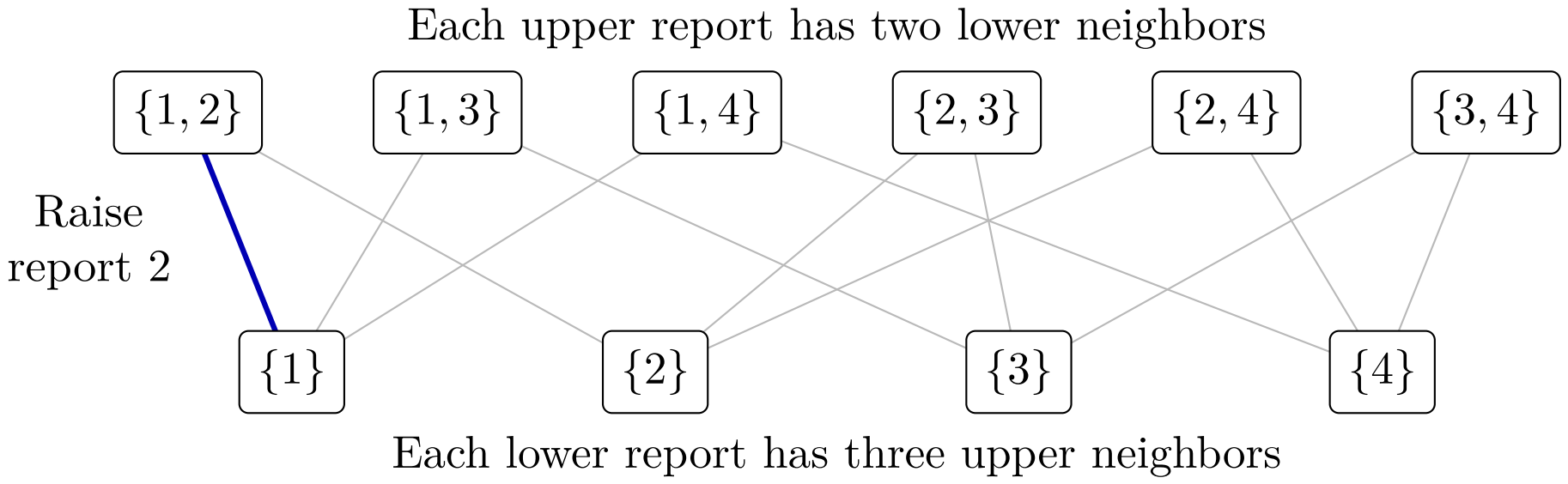
\begin{figure}[ht]
\centering
\begin{tikzpicture}[x=1cm,y=1cm,
  report/.style={draw,rounded corners=2pt,fill=white,inner sep=4pt,font=\small}]
  \coordinate (a) at (-4.2,0);
  \coordinate (b) at (-1.4,0);
  \coordinate (c) at (1.4,0);
  \coordinate (d) at (4.2,0);
  \coordinate (ab) at (-5,2.0);
  \coordinate (ac) at (-3,2.0);
  \coordinate (ad) at (-1,2.0);
  \coordinate (bc) at (1,2.0);
  \coordinate (bd) at (3,2.0);
  \coordinate (cd) at (5,2.0);
  \foreach \lo/\hi in {a/ab,b/ab,a/ac,c/ac,a/ad,d/ad,b/bc,c/bc,b/bd,d/bd,c/cd,d/cd}
    {\draw[gray!55] (\lo)--(\hi);}
  \draw[very thick,blue!70!black] (a)--(ab);
  \node[report] at (a) {$\{1\}$};
  \node[report] at (b) {$\{2\}$};
  \node[report] at (c) {$\{3\}$};
  \node[report] at (d) {$\{4\}$};
  \node[report] at (ab) {$\{1,2\}$};
  \node[report] at (ac) {$\{1,3\}$};
  \node[report] at (ad) {$\{1,4\}$};
  \node[report] at (bc) {$\{2,3\}$};
  \node[report] at (bd) {$\{2,4\}$};
  \node[report] at (cd) {$\{3,4\}$};
  \node[anchor=west,font=\small,align=center,text width=1.4cm] at (-6.6,1.0)
    {Raise report 2};
  \node[font=\small] at (0,2.65) {Each upper report has two lower neighbors};
  \node[font=\small] at (0,-0.65) {Each lower report has three upper neighbors};
\end{tikzpicture}
\caption{Adjacent layers for $k=4$ and $t=2$. Each node lists the members of $K_i$ reporting high. Each edge changes one report from low to high. The highlighted edge adds agent 2. Each upper node has $t=2$ lower neighbors, and each lower node has $k-t+1=3$ upper neighbors.}\label{fig:adjacent-layers}
\end{figure}

\begin{proof}
Fix a $t$-element subset $J$ of $K_i$ and an agent $r$ in $J$. Raising this agent's report from low to high changes $v_{J\setminus\{r\}}$ to $v_J$ without changing any other report. The expected-service monotonicity in~\eqref{eq:monotonicity} therefore gives
\[
 \mathbb E[X_r(v_J)]\ge
 \mathbb E[X_r(v_{J\setminus\{r\}})].
\]
Here each expectation averages only over the simulator's coins. Sum over $r\in J$ and average over uniform $t$-element sets $J$. On the high side,
\begin{equation}\label{eq:high-side}
 \mathbb E_t\!\left[\sum_{r\in J}X_r(v_J)\right]
 \le tp_t+\ell.
\end{equation}
If $J_P=i$, at most $t$ units are served in $J$. Otherwise at most $\ell$ units are served there, by~\eqref{eq:overlap-event} and $X\le P$.

On the low side, retain only executions with $J_P=i$, using nonnegativity for the rest. As Figure~\ref{fig:adjacent-layers} illustrates, the pairs $(J,r)$ with $r\in J$ correspond bijectively to pairs $(J',r)$ with $J'=J\setminus\{r\}$ and $r\in K_i\setminus J'$. Each $J'$ has $k-t+1$ such choices of $r$. The retained contribution is
\begin{align}
 &\frac{1}{\binom kt}
 \sum_{\substack{J'\subseteq K_i\\|J'|=t-1}}
 \mathbb E\!\left[
      \mathbf 1_{\{J_P=i\}}
      \sum_{r\in K_i\setminus J'}X_r(v_{J'})
      \right]\notag\\
 &\quad=\frac{\binom{k}{t-1}}{\binom kt}
       \bigl((k-t+1)p_{t-1}-z_{t-1}\bigr)
 =tp_{t-1}-\frac{t}{k-t+1}z_{t-1}.
 \label{eq:low-side}
\end{align}
For each execution at $v_{J'}$ we use the same parent for every $r$. When $J_P=i$, the inner sum is $(k-t+1)-\sum_{r\in K_i\setminus J'}(1-X_r(v_{J'}))$, giving the term $z_{t-1}$ by~\eqref{eq:layer-quantities}. The last equality uses $\binom{k}{t-1}/\binom kt=t/(k-t+1)$.

Comparing~\eqref{eq:high-side} with~\eqref{eq:low-side} and then applying~\eqref{eq:discard-bound} yields
\[
 p_{t-1}-p_t
 \le\frac{\ell}{t}+\frac{z_{t-1}}{k-t+1}
 \le\frac{\ell}{t}+\frac{2D_{t-1}}{k-t+1}.
\]
\end{proof}

To convert sums over layers into expectations under truthful reporting, we need a lower bound on the probability of each central layer.

\begin{claim}[Probability of central layers]\label{cl:layer-mass}
Recall that $T_i=|K_i\cap V|$ and $C=[t_0-g,t_0+g]$ as in~\eqref{eq:layer-intervals}. For an absolute $\alpha>0$ and every $t\in C$,
\begin{equation}\label{eq:central-layer-mass}
 \lambda_t:=\Pr(T_i=t\mid\mathcal I,W_i)=2^{-k}\binom kt\ge\alpha/g.
\end{equation}
\end{claim}
\begin{proof}
The $k$ reports in $K_i$ are independent fair bits. Write $t=k/2+x$ with $|x|\le g=\sqrt k$. Applying Stirling's formula directly to $2^{-k}k!/(t!(k-t)!)$ and expanding the logarithm about $x=0$ gives
\[
 2^{-k}\binom kt=\Theta(k^{-1/2})\exp\!\left(-2x^2/k+O(x^4/k^3)\right)
 =\Theta(1/g).\qedhere
\]
\end{proof}

Fix the instance $\mathcal I$ and the reports $W_i$ outside $K_i$ so that $I_i$ holds. The next lemma shows that either the simulator incurs an expected deficit of $\Omega(g)$ on the central layers, or with constant probability the truthful report lies in the upper interval and the simulator uses the ineligible group $S_i$ as its parent.

\begin{lemma}[Cost on a fixed subcube]\label{lem:subcube-cost}
There are absolute constants $c_1,c_2>0$ such that for all sufficiently large $n$ and all $\mathcal I,W_i$ satisfying $I_i$, with $C$ and $C_+$ as in~\eqref{eq:layer-intervals},
\begin{equation}\label{eq:subcube-cost}
 \mathbb E\!\left[D\mathbf1_{\{T_i\in C\}}\mid\mathcal I,W_i\right]
 \ge c_1g-c_2g\Pr(J_P=i,\,T_i\in C_+\mid\mathcal I,W_i).
\end{equation}
\end{lemma}

\begin{proof}
Choose endpoints $r_-\in C_-$ and $r_+\in C_+$ from the intervals in~\eqref{eq:layer-intervals}. For $r_-<t\le r_+$ we have $t,k-t+1\ge k/3$ for large $k$. By~\eqref{eq:lower-layer-use} and Lemma~\ref{lem:adjacent-layers},
\begin{align*}
 1&=(1-p_{r_-})+\sum_{t=r_-+1}^{r_+}(p_{t-1}-p_t)+p_{r_+}\\
 &\le\frac{2D_{r_-}}g+\sum_{t=r_-+1}^{r_+}
 \left(\frac{3\ell}k+\frac{6D_{t-1}}k\right)+p_{r_+}.
\end{align*}
Since $r_+-r_-\le 2g$ and $k=g^2$, this gives
\begin{equation}\label{eq:unaveraged-subcube-cost}
 1\le\frac{2D_{r_-}}g+p_{r_+}
          +\frac{6\ell}{g}
          +\frac6k\sum_{t\in C}D_t.
\end{equation}
Average~\eqref{eq:unaveraged-subcube-cost} over independent uniform endpoints. As $|C_-|,|C_+|\ge g/2$, we obtain
\begin{align}
 1-\frac{6\ell}{g}
 &\le \frac{4}{g^2}\sum_{t\in C_-}D_t+\frac{6}{k}\sum_{t\in C}D_t+
 \frac2g\sum_{t\in C_+}p_t\notag\\
 &\le\frac{10}{g^2}\sum_{t\in C}D_t+\frac2g\sum_{t\in C_+}p_t.
 \label{eq:averaged-subcube-cost}
\end{align}
Conditional on $T_i=t$, the high reports in $K_i$ form a uniform $t$-element subset. By Claim~\ref{cl:layer-mass},
\begin{align*}
 \mathbb E[D\mathbf1_{\{T_i\in C\}}\mid\mathcal I,W_i]
 &=\sum_{t\in C}\lambda_t D_t\ge\frac\alpha g\sum_{t\in C}D_t,\\
 \Pr(J_P=i,T_i\in C_+\mid\mathcal I,W_i)
 &=\sum_{t\in C_+}\lambda_t p_t\ge\frac\alpha g\sum_{t\in C_+}p_t.
\end{align*}
Substituting into~\eqref{eq:averaged-subcube-cost} and rearranging gives
\begin{align*}
 \mathbb E[D\mathbf1_{\{T_i\in C\}}\mid\mathcal I,W_i]
 &\ge \frac{\alpha g}{10}\left(1-\frac{6\ell}{g}\right)
 -\frac g5\Pr(J_P=i,\,T_i\in C_+\mid\mathcal I,W_i).
\end{align*}
Since $\ell/g=h^{-6}=o(1)$, we may take $c_1=\alpha/20$ and $c_2=1/5$.
\end{proof}

\section{Completion of the proof}\label{sec:completion}

\begin{proof}[Proof of Theorem~\ref{thm:main}]
Multiply~\eqref{eq:subcube-cost} in Lemma~\ref{lem:subcube-cost} by $\mathbf1_{I_i}$ and take expectations. Since $I_i$ is determined by $(\mathcal I,W_i)$, the tower property gives
\[
 \mathbb E[D\mathbf1_{I_i}\mathbf1_{\{T_i\in C\}}]
 \ge c_1g\Pr(I_i)-c_2g\Pr(I_i,\,J_P=i,\,T_i\in C_+).
\]
By Claim~\ref{cl:separation}, the events $I_i\cap\{T_i\in C\}$ are pairwise disjoint. Summing over $i$ and using $D\ge0$ yields
\[
 \mathbb ED\ge c_1g\sum_i\Pr(I_i)
 -c_2g\sum_i\Pr(I_i,\,J_P=i,\,T_i\in C_+).
\]

Recall that $\mathcal F$ in Lemma~\ref{lem:adaptive-discovery} is the event that $V$ is balanced and the simulator discovers a group with score at least $b$ and count above $t_0+d$ at $V$. Each event in the second sum implies $\mathcal F$. Indeed, $J_P=i$ certifies discovery. By Claim~\ref{cl:separation} and~\eqref{eq:layer-intervals}, the truthful profile is balanced and
\[
 s_i(V)\ge a+g\ge b,\qquad T_i\ge t_0+g/2>t_0+d,
\]
since $d/g=L^{-6}=o(1)$. The events in the second sum are disjoint, so that sum is at most $\Pr(\mathcal F)$. We can now use the unconditional discovery bound. By Lemmas~\ref{lem:stable-probability} and~\ref{lem:adaptive-discovery},
\begin{equation}\label{eq:global-deficit}
 \mathbb ED\ge c_1c_0g-c_2g\Pr(\mathcal F)
 =(c_1c_0-o(1))g.
\end{equation}
Lemma~\ref{lem:improvements} gives $\mathbb EU=o(g)$. Averaging~\eqref{eq:welfare-decomposition} now yields
\begin{equation}\label{eq:average-welfare-loss}
 \mathbb E_{\mathcal I}\!\left[W(A_{\mathcal I})-W(M^{A_{\mathcal I}})\right]
 =\mathbb ED-\mathbb EU=\Omega(g).
\end{equation}
Some fixed list attains at least this average loss. Its oracle is deterministic, and $g=h^9=\Theta(n^{9/50})$ by~\eqref{eq:construction-asymptotics}. All estimates are uniform over simulators satisfying the hypotheses, so the constant and the threshold $n_0$ are independent of $M$.
\end{proof}

\section*{Disclosure of AI assistance}
This work resulted from extensive interaction between the authors and OpenAI's GPT Astra, with the authors providing suggestions and critically checking the model's responses through iterative exchanges. The authors directed the process and evaluated the proposed ideas and arguments. Responsibility for the results' correctness and the paper's final content rests with the authors.

\medskip
\noindent Lean files formalizing the main theorem are available on \href{https://github.com/kbanihashem/dsic-lean}{GitHub}.

\bibliographystyle{plainnat}
\bibliography{references}
\end{document}